\documentclass[%
reprint,
amsmath,amssymb,
aps,
prd,
sort&compress,
merge
]{revtex4-2}
\usepackage{slashed}
\usepackage{amsmath}
\usepackage{graphicx}
\usepackage{dcolumn}
\usepackage{bm}
\usepackage[colorlinks,citecolor=blue,urlcolor=blue,linkcolor=blue]{hyperref}
\usepackage[mathlines]{lineno}
\usepackage{color} 
\usepackage{xcolor} 
\usepackage{color} 

\newcounter{YJC}

\begin{document}

\widetext

\title{ Leggett inequality is violated by a  two-qubit pure state if and only if  its concurrence is larger than 0.8960}

\author{Ji-Chong Yang} 

\affiliation{Department of Physics, Liaoning Normal University, Dalian 116029, China}
\affiliation{Center for Theoretical and Experimental High Energy Physics, Liaoning Normal University, Dalian 116029, China}

\author{Yu Shi} 
\affiliation{Wilczek Quantum Center, Shanghai Institute for Advanced Studies, Shanghai 201315,  China}
\affiliation{University of Science and Technology of China,  Hefei 230026,  China }
%
%
%
\vskip 0.25cm

\date{ }

\begin{abstract}

It is well known that  any nonzero entanglement of a  two-qubit pure state enables a violation of the Bell or Clauser-Horne-Shimony-Holt inequality, as a consequence of local realism.  In contrast,  the relation between entanglement and the violation of  Leggett inequality, as a consequence of  crypto-nonlocal realism, has not been clear.  For arbitrary  two-qubit  pure states,  we show that merely nonzero entanglement is insufficient  for  Leggett  inequality violation, rather,  no violation is possible unless the concurrence exceeds a finite threshold $C_0 = -1 + \frac{2}{\pi}\sqrt{\pi^2 - 1} \approx 0.896$.  
We show that this threshold arises universally once optimization over measurement bases and geometries is taken into account. We provide analytical and numerical evidence that the condition  is both sufficient and necessary.  For all two-qubit  pure states with less concurrence, the Leggett inequality cannot be violated by any measurement configuration, consequently,   most entangled states, except those with sufficiently large concurrence, remain compatible with crypto-nonlocal realism.  
We also generalize Leggett inequality from orthogonal planes of directions of  polarization  measurement  the case of arbitrary angle between the planes,   and the minimum concurrence is  found to depend on the angle, and indicates that the smaller the angle,  the more difficult to violate  inequality.  We also generalize to the case that one direction is on the surface of a cone, in which the sufficient and necessary conditions differ.  Our work demonstrates that violation of Leggett-like inequalities probes a stronger form of nonclassical correlation that is inaccessible to most of the entangled states.
\end{abstract}

\maketitle

\section{\label{sec:1}Introduction}

The indeterministic  features of quantum mechanics~(QM) have troubled many physicists throughout its history~\cite{Einstein:1935rr}. 
Hidden-variable models  respecting    realism were constructed to account for its probabilistic features~\cite{Bohm:1951xw,Bohm:1951xx}. 
In 1964, Bell presented Bell's inequality~(BI) to rule out local hidden-variable models~(LHVM)~\cite{Bell:1964kc}, which was later generalized to the Clauser-Horne-Shimony-Holt inequality~(CHSHI)~\cite{Clauser:1969ny}, which  
has been tested in many experiments.
In 2003, Leggett proposed the Leggett inequality~(LI) to rule out the so-called crypto-nonlocal (CN)  hidden-variable models~\cite{LeggettInequality}, a class of nonlocal hidden-variable models that can violate the CHSHI~\cite{LeggettInequalityExp}. 
Experimental violations of the LI have also been observed~\cite{LeggettInequalityExp,PhysRevLett.99.210406,PhysRevLett.99.210407,PhysRevA.77.032339,nphys1020,Romero_2010,Hasegawa_2012}. 
More recently, the violation of LI  by nonmaximally entangled states has also been studied theoretically and demonstrated experimentally~\cite{Zhang:2024}.

BI and CHSHI are inequalities of correlations, each of which is of the two spins or polarizations measured in two directions.  For BI, three pairs of directions are chosen among three directions. In CHSHI, four pairs of directions are chosen among four directions  on a same plane. For LI,  one pair of  directions should be  on the   plane orthogonal to the plane of the other pairs of directions.

We also make two generalizations of  the spin configurations. One is to generalize the angle between the spin  planes to be arbitrary. Another is that two directions are on a plane while the other two directions are on a cone. 

For two-qubit  pure state,  CHSHI  can be violated whenever the entanglement is nonzero. We find that    LI can be violated only if the concurrence  $C$ ~\cite{Wootters:1997id} exceeds a minimum value $C_0=-1+2\sqrt{\pi ^2-1}/\pi$, moreover,  $C>C_0$ is   both sufficient and necessary for the violation of the LI.


\section{\label{sec:2}An introduction to Leggett inequality}

\begin{figure*}[t]
\centering
\includegraphics[width=0.98\textwidth]{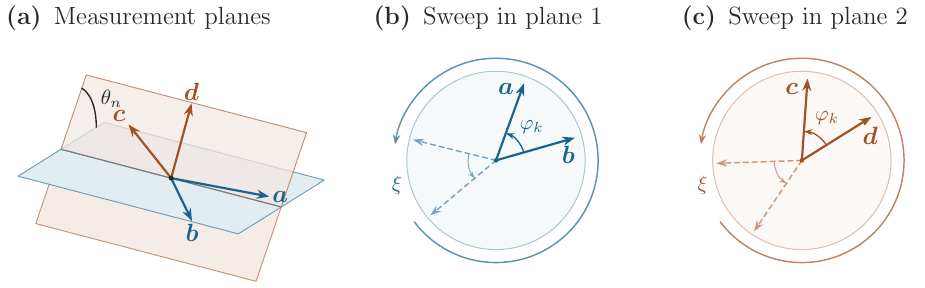}
\caption{Two-plane measurement of $S$. (a) The measurement planes meet at an angle $\theta_n$, with $\theta_n=\pi/2$ for the orthogonal-plane inequality. (b,c) Each pair of measurement directions rotates together while its relative angle $\varphi_k$ is held fixed.}
\label{fig:measurement-S}
\end{figure*}

The important feature of CN models is that there exists definite (realistic) polarization ${\bf u}$, but in observations,  the hidden variables average should be made over, and ensemble average  of  the polarizations should  also be averaged in obtaining the correlation function.  The polarization can be determined via measurements~\cite{LeggettInequalityExp}, such that (i) the observable is the outcome of a detector, which is called  a polarizer, configured with a  transmission direction ${\bf p}$; (ii) the outcome $A$ is dichotomic  $\pm 1$, and its expectation value satisfies Malus's law, $\bar{A}={\bf u}\cdot {\bf p}$. In other words, there exists a vector ${\bf p}_0$ such that $\bar{A}=1$, and for any other configuration ${\bf p}_1$ one has $\bar{A}={\bf p}_0\cdot {\bf p}_1$.  The polarization of the state is thus defined by measurement as ${\bf p}_0$.

In the case of two qubits, one can measure the correlation function $P({\bf a},{\bf b})$, defined as the expectation value of $AB$, where $A$ and $B$ are the dichotomic signals from two polarizers configured with ${\bf a}$ on the left and ${\bf b}$ on the right. The CHSHI states that in a local realisticmodel $|P({\bf a},{\bf b})-P({\bf a}',{\bf b})+P({\bf a},{\bf b}')+P({\bf a}',{\bf b}')|\leq 2$.

Let ${\bf u}$ and ${\bf v}$ be the polarizations of the two particles and ${\bf a},{\bf b}$ the polarizer directions on the left and right.  CN hidden variable theories are based on the assumption that the measurement result is a hidden-variable average  of the realistic value which may depend on both polarizer directions, in details~\cite{LeggettInequality,LeggettInequalityExp},
\begin{equation}
\begin{split}
&\bar{A}=\int d\lambda \rho _{{\bf u},{\bf v}}(\lambda)A({\bf u},{\bf v},{\bf a},{\bf b},\lambda) = {\bf u}\cdot {\bf a},\\
&\bar{B}=\int d\lambda \rho _{{\bf u},{\bf v}}(\lambda)B({\bf u},{\bf v},{\bf a},{\bf b},\lambda) = {\bf v}\cdot {\bf b},\\
&\overline{AB}({\bf u},{\bf v},{\bf a},{\bf b})\\
&=\int d\lambda \rho _{{\bf u},{\bf v}}(\lambda)A({\bf u},{\bf v},{\bf a},{\bf b},\lambda)B({\bf u},{\bf v},{\bf a},{\bf b},\lambda),\\
&P({\bf a},{\bf b})=\langle AB\rangle = \int d{\bf u}d{\bf v}F({\bf u},{\bf v})\overline{AB}({\bf u},{\bf v},{\bf a},{\bf b}),\\
\end{split}
\label{eq.2.0.5}
\end{equation}
where $\lambda$ represents the  hidden variables,  $\rho$ and $F$ are distribution functions of  $\lambda$  and the polarizations. One can set an axis in the plane spanned by ${\bf a}$ and ${\bf b}$ and write the correlation function as $P_{\bf a,b}(\phi _L, \phi _R)$, where $\phi _{L,R}$ are the angles between ${\bf a},{\bf b}$ and the axis, and the subscript ${\bf a,b}$ denotes the plane. Fig.~\ref{fig:measurement-S} shows the two measurement planes and the sweeps at fixed relative angle. 

LI states that when ${\bf a},{\bf b}$ lie in one plane and ${\bf c},{\bf d}$ lie in a plane orthogonal to it, one has~\cite{LeggettInequality,LeggettInequalityExp},
\begin{equation}
\begin{split}
&|\bar{P}_{{\bf a},{\bf b}}(\varphi _1)+\bar{P}_{{\bf a},{\bf b}}(\varphi _2)|+|\bar{P}_{{\bf c},{\bf d}}(\varphi _1)+\bar{P}_{{\bf c},{\bf d}}(\varphi _2)|\\
&\leq 4-\frac{4}{\pi}\left|\sin (\frac{\varphi_1-\varphi _2}{2})\right|,\\
\end{split}
\label{eq.2.0.6}
\end{equation}
with,
\begin{equation}
\begin{split}
&\xi = \frac{\phi _L + \phi _R}{2},\;\;\varphi = \phi _L-\phi _R,\;\;\bar{P}(\varphi)=\int \frac{d\xi}{2\pi} P(\xi, \varphi).\\
\end{split}
\label{eq.2.0.7}
\end{equation}

Now we come to QM. First we show the polarization description is valid for  a single qubit. Starting from the general state,
\begin{equation}
\begin{split}
&|\psi\rangle = \left(\cos \frac{\theta_u}{2}|\uparrow\rangle + e^{i\rho_u} \sin \frac{\theta_u}{2} |\downarrow \rangle\right)=U(\mathbf{u})|\uparrow\rangle,\\
\end{split}
\label{eq.2.0.1}
\end{equation}
which can be described in terms of the polarization vector   ${\bf u}(\theta _u, \rho _u)=(\cos \rho_u \sin \theta_u, \sin \rho_u \sin \theta_u, \cos \theta_u)$, and 
\begin{equation} 
U({\bf u})  =\left( \cos\frac{\theta_u}{2}  + 
\sin \frac{\theta_u}{2}\left (i \sin(\rho_ u)\sigma ^x-i \cos (\rho _u)\sigma ^y\right)\right), 
\label{eq.2.0.2}
\end{equation}
where $\sigma ^{x,y}$ are the Pauli matrices. 

We define the signal such that $A=1$ when $U({\bf p})|\uparrow\rangle$ is detected, i.e. when ${\bf p}={\bf u}$ and $A=-1$ when $U({\bf p})|\downarrow\rangle$ is detected,  i.e. when ${\bf p}=-{\bf u}$.  ${\bf p}$ is a vector configuring the detector and $U({\bf p})$ is the rotation matrix given by 
Eq.~(\ref{eq.2.0.2}) with  ${\bf u}$ replaced as ${\bf p}$.  In general, for an arbitrary state, 

In general, 
 ${\bf p}(\theta,\rho)=(\cos\rho\sin\theta,\,\sin\rho\sin\theta,\,\cos\theta)$,

 \begin{equation} 
 \bar{A}=| \langle \uparrow |U^\dagger(\mathbf{p}) | \psi \rangle|^2-|\langle \downarrow |U^\dagger(\mathbf{p}) | \psi \rangle|^2={\bf u}\cdot {\bf p}. \label{eq.2.0.3}
 \end{equation}
 
The correlation function $P({\bf a},{\bf b})$  can be obtained as 

\begin{equation}
P({\bf a},{\bf b})=p^{++}+p^{--}-p^{+-}-p^{-+},
\end{equation}
where,
\begin{equation}
\begin{split}
&p^{\pm\pm}({\bf a},{\bf b})=\left|\langle f^{\pm} _Lf^{\pm} _R|U_{\rm L}^\dagger({\bf a})\otimes U_{\rm R}^\dagger({\bf b})|\Psi\rangle \right|^2,\\
&f^+_{L,R}=|\uparrow\rangle _{L,R},\;\;f^-_{L,R}=|\downarrow \rangle _{L,R}.\\
\end{split}
\label{eq.2.0.9}
\end{equation}
For example, if we take ${\bf a},{\bf b}$ from ${\bf y}$-${\bf z}$ plane such that ${\bf a},{\bf b}={\bf p}(\phi _{L,R},\tfrac{\pi}{2})$, and ${\bf c},{\bf d}$ from ${\bf x}$-${\bf z}$ plane such that ${\bf c},{\bf d}={\bf p}(\phi _{L,R},\pi)$, with,
\begin{equation}
\begin{split}
&|\Psi \rangle = x|\uparrow _L\uparrow  _R\rangle+y|\uparrow _L\downarrow _R\rangle+z|\downarrow _L\uparrow _R\rangle+w|\downarrow _L \downarrow _R\rangle,\\
\end{split}
\label{eq.2.0.10}
\end{equation}
$\bar{P}_{{\bf a},{\bf b}}(\varphi)$ is obtained by rewriting $P({\bf a},{\bf b})$ as $P_{\bf a,b}(\phi_L,\phi_R)$ and integrating over $\xi$ in Eq.~(\ref{eq.2.0.7}),
\begin{equation}
\begin{split}
&\bar{P}_{{\bf a},{\bf b}}(\varphi)=\frac{|w-x|^2-|y-z|^2}{2}\cos(\varphi)\\
&-{\rm Im}\left((w-x)(y-z)^*\right)\sin (\varphi),\\
&\bar{P}_{{\bf c},{\bf d}}(\varphi)=\frac{|w+x|^2-|y-z|^2}{2}\cos(\varphi)\\
&+{\rm Re}\left((w+x)(y-z)^*\right)\sin (\varphi).\\
\end{split}
\label{eq.2.0.11}
\end{equation}

For simplicity, we denote   
\begin{equation}
\begin{split}
&S_{\rm LI}(\varphi _1, \varphi _2) \equiv 4-\frac{4}{\pi}\left|\sin (\frac{\varphi_1-\varphi _2}{2})\right|,\\
&S_{\rm QM}(\varphi _1, \varphi _2)\\
& \equiv|\bar{P}_{{\bf a},{\bf b}}(\varphi _1)+\bar{P}_{{\bf a},{\bf b}}(\varphi _2)|+|\bar{P}_{{\bf c},{\bf d}}(\varphi _1)+\bar{P}_{{\bf c},{\bf d}}(\varphi _2)|.\\
\end{split}
\label{eq.2.0.12}
\end{equation}

\begin{figure}
\includegraphics[width=0.8\hsize]{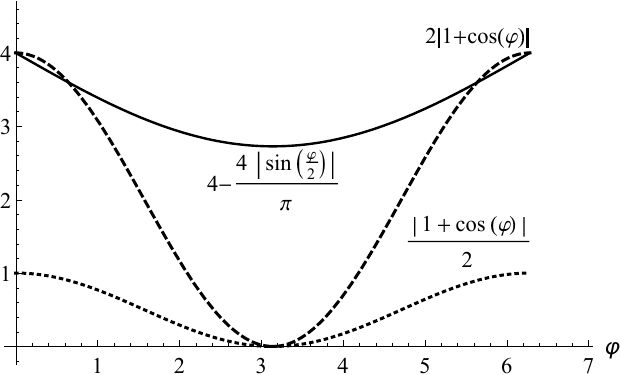}
\caption{The correlation functions in QM and the upper bound in CN. The solid line is $S_{\rm LI}$. The dashed line is $S_{\rm QM}$ when $x=w=0,y=-z=\sqrt{2}/2$. The dotted line is $S_{\rm QM}$ when $x=y=z=1/2,w=-1/2$. For the second case the LI cannot be violated for any $\varphi$.}
\label{fig:maximunEntangled}
\end{figure}

For a maximally entangled state with $w=x=0$ and $y=-z=\sqrt{2}/2$, one has $S_{\rm QM}(\varphi, 0)=2|1+\cos (\varphi)|$. $S_{\rm LI}(\varphi, 0)$ and $S_{\rm QM}(\varphi, 0)$ are depicted in Fig.~\ref{fig:maximunEntangled}, where one can see  that in this case  the LI is violated when $0<\varphi < 2\tan ^{-1}\left((\pi^2-1)^{-1/2}\right)\approx 0.648$ and $5.635\approx 2\pi - 2\tan ^{-1}\left((\pi^2-1)^{-1/2}\right) < \varphi < 2\pi$.

The entanglement of a two-qubit pure state can be quantified by the concurrence $C=\left|\langle \Psi | \sigma _y\otimes \sigma _y|\Psi ^*\rangle\right|=2\left|yz-xw\right|$~\cite{Wootters:1997id}.
In QM, the maximum of the left-hand side of the CHSHI depends on the concurrence of the two-qubit pure state as $\max_{\bf a,b,a',b'} |P({\bf a},{\bf b})-P({\bf a}',{\bf b})+P({\bf a},{\bf b}')+P({\bf a}',{\bf b}')|=2\sqrt{1+C^2}$~\cite{Gisin:1991vpb}. This is why   CHSHI can be violated whenever entanglement is present~($C>0$). 

However, the situation is different for the LI. For example, choosing the two planes as the ${\bf x}-{\bf z}$ and ${\bf y}-{\bf z}$ planes and using Eq.~(\ref{eq.2.0.11}) with $\varphi _2=0$, we find for three different states all with $C=1$: $S_{\rm QM}^{x=w=0,y=-z=\frac{\sqrt{2}}{2}}=2\left|1+\cos (\varphi )\right|$, $S_{\rm QM}^{x=y=z=\frac{1}{2},w=-\frac{1}{2}}=\left|1+\cos (\varphi )\right|/2$ and $S_{\rm QM}^{x=w=0,y=z=\frac{\sqrt{2}}{2}}=0$. They are shown in Fig.~\ref{fig:maximunEntangled}. Although these three states are all maximally entangled, only the state with $x=w=0$ and $y=-z=\sqrt{2}/2$ can violate the LI.

The reason lies in the definition of the correlation function and the polarizer in QM. As can be seen from Eq.~(\ref{eq.2.0.9}),  the polarizer  does specify a basis, whereas the concurrence is basis-independent. 
In CN models, the only constraint is Malus's law as in Eq.~(\ref{eq.2.0.5}).  One can use  polarizers with another basis, $|\uparrow ' _R\rangle = -|\uparrow _R\rangle$ and $|\downarrow ' _R\rangle = |\downarrow _R\rangle$, without violating Malus's law $\bar{B}={\bf v}\cdot {\bf b}$. Now $f^+_R=|\uparrow ' _R\rangle$, $f^-_R=|\downarrow ' _R\rangle$ in Eq.~(\ref{eq.2.0.9})   defining the correlation function. With $|\Psi \rangle = \left(|\uparrow _L \downarrow _R\rangle+ |\downarrow _L \uparrow _R\rangle\right)/\sqrt{2}=\left(|\uparrow _L \downarrow' _R\rangle- |\downarrow _L \uparrow' _R\rangle\right)/\sqrt{2}$, we find that by choosing a suitable basis, the state with $x=w=0$ and $y=z=\sqrt{2}/2$ can also violate the LI.

\section{\label{sec:3}The minimum concurrence as a sufficient condition}

We have shown that if the planes are chosen as the ${\bf x}-{\bf z}$ and ${\bf y}-{\bf z}$ planes, even some states with $C=1$ cannot violate the LI; nevertheless, by redefining the polarizers and the correlation functions in a different basis, while keeping the single-particle signals on both sides obeying Malus's law, the LI can be violated for the same state. The question then arises: given a two-qubit pure state with a certain concurrence, can one always find a basis and two planes such that the LI is violated?

In the following, we consider a more general version of the LI. Consider two planes not necessarily orthogonal, and denote the angle between the normals of the planes ${\bf a}$-${\bf b}$ and ${\bf c}$-${\bf d}$ by $\theta _n$; it can be shown~(see Appendix~\ref{sec:ap1}) that
\begin{equation}
\begin{split}
&|P_{\bf a,b}(\varphi _1)+P_{\bf a,b}(\varphi_2)|+|P_{\bf c,d}(\varphi _1)+P_{\bf c,d}(\varphi _2)|\\
&\leq 4-\frac{4}{\pi}\left|\sin (\frac{\varphi_1-\varphi _2}{2})\right|\sqrt{1-|\cos (\theta_n)|}.\\
\end{split}
\label{eq.3.1}
\end{equation}
Hence the orthogonal case and the parallel case are two limiting cases with $\theta_n=\pi/2$ and $\theta_n=0$, respectively. 

Furthermore it can be shown that for the special class of pure two-qubit states 
\begin{equation}
\begin{split}
&\Psi = y|\uparrow _L\downarrow _R\rangle+z|\downarrow _L\uparrow _R\rangle,\\
\end{split}
\label{eq.3.2}
\end{equation}
with $y,z\in \mathbb{R}$ and $yz<0$, a necessary and sufficient condition on the concurrence $C$ for the violation of the LI in Eq.~(\ref{eq.3.1}) can be found.
In this case, using $\bar{P}_{{\bf x,-z}}(\varphi)$ and $\bar{P}_{{\bf y,-z}}(\varphi)$ calculated in Eq.~(\ref{eq.2.0.11}), we find,
\begin{equation}
\begin{split}
&S_{\rm QM}(\varphi _1,\varphi _2)=|y''-z''|^2\left|\cos(\varphi _1)+\cos(\varphi _2)\right|.\\
\end{split}
\label{eq.3.3}
\end{equation}
On the other hand, one can verify that for any two real numbers $X$ and $Y$,
\begin{equation}
\begin{split}
&4-\frac{4\sqrt{1-|\cos(\theta _n)|}}{\pi}\left|\sin\left(\frac{\varphi _1-\varphi _2}{2}\right)\right|\\
&-\left|X\left(\cos(\varphi _1)+\cos(\varphi _2)\right)+Y\left(\sin(\varphi _1)+\sin(\varphi _2)\right)\right|\\
&\geq 4-\frac{2 \sqrt{\pi ^2 \left(X^2+Y^2\right)+4(1-|\cos(\theta _n)|)}}{\pi }.
\end{split}
\label{eq.3.4}
\end{equation}
One of the solutions when the equality of  Eq.~(\ref{eq.3.4}) is attained can be written as,
\begin{equation}
\begin{split}
&\varphi _1+\varphi _2=2 \tan ^{-1}\left(\frac{Y}{X}\right),\\
&\varphi _1-\varphi _2=2 \cot ^{-1}\left(\frac{\pi  \sqrt{X^2+Y^2}}{2\sqrt{1-|\cos (\theta _n)|}}\right).
\end{split}
\label{eq.3.5}
\end{equation}
In our case, we have $X=|y''-z''|^2$, $Y=0$, and $X^2+Y^2=(1+C(\theta_n))^2$. 
From Eq.~(\ref{eq.3.4}), we find that when $C(\theta_n)$ is large enough, the right-hand side of Eq.~(\ref{eq.3.4}) can become negative.
By solving $4-2\sqrt{\pi ^2 (1+C_0(\theta_n))^2+4(1-|\cos (\theta _n)|)}/\pi=0$, we find a solution,
\begin{equation}
\begin{split}
&C_0(\theta_n)=\frac{2\sqrt{\pi^2+|\cos(\theta _n)| - 1}}{\pi}-1,
\end{split}
\label{eq.3.6}
\end{equation}
such that when $C(\theta_n)>C_0(\theta_n)$, one has $\min \left(S_{\rm LI}-S_{\rm QM}\right)=4-2 \sqrt{\pi ^2 \left(X^2+Y^2\right)+4(1-|\cos (\theta _n)|)}/\pi < 0$.
So $C(\theta_n)>C_0(\theta_n)$ is a sufficient condition for the violation of the LI.
When $\theta _n=\pi/2$, $C_0=-1+2\sqrt{\pi^2-1}/\pi\approx 0.8960$.

On the other hand, when $C(\theta_n)\leq C_0(\theta_n)$, Eq.~(\ref{eq.3.4}) implies $S_{\rm LI}\geq S_{\rm QM} + \epsilon$ with $\epsilon=4-2 \sqrt{\pi ^2 \left(X^2+Y^2\right)+4(1-|\cos (\theta _n)|)}/\pi\geq 0$, so the LI cannot be violated. Therefore, $C(\theta_n)>C_0(\theta_n)$ is at the same time a necessary condition for the violation of the LI.

For the class of pure two-qubit states in the form of Eq.~(\ref{eq.3.2}), the LI can be violated if and only if $C(\theta_n)>C_0(\theta_n)$, with $C_0(\theta_n)$ given in Eq.~(\ref{eq.3.6}). Moreover, 
as shown in Appendix~\ref{sec:ap2},  any  two-qubit pure state can be rewritten in a certain of the polarizers as  $\Psi = y|\uparrow _L\downarrow _R\rangle+z|\downarrow _L\uparrow _R\rangle$ with $y,z\in \mathbb{R}$ and $yz\leq0$.
Hence  for all pure two-qubit states in Eq.~(\ref{eq.2.0.10}) with $C(\theta_n)>C_0(\theta_n)$, one can always find a basis such that $w=x=0$ and $yz<0$; measuring $S_{\rm QM}$ with the ${\bf x}-{\bf z}$ plane and its rotation about $z$ by $\theta_n$ at $\varphi _1$ and $\varphi _2$ chosen according to Eq.~(\ref{eq.3.5}) then gives $S_{\rm QM}>S_{\rm LI}$, i.e., the LI is violated. 
$C(\theta_n)>C_0(\theta_n)$ is thus a sufficient condition of the LI violation for  all   two-qubit  pure states.

\section{\label{sec:4}The minimum concurrence as a necessary condition}

To prove necessity, we must show that for every pure two-qubit state with $C(\theta_n)\leq C_0(\theta_n)$, the inequality $S_{\rm QM}\leq S_{\rm LI}$ holds for every choice of local bases, measurement planes, and angles $\varphi_1,\varphi_2$.
Section~\ref{sec:3} gives settings that produce a violation above the threshold. To rule out a violation at or below it, we need a bound on $S_{\rm QM}$ that applies to all settings.

For a given pure state $|\Phi\rangle$, define its $3\times 3$ spin correlation matrix $T$ in the experimental bases by
\[
 T_{ij}=\langle\Phi|\sigma_i\otimes\sigma_j|\Phi\rangle,
 \qquad i,j\in\{x,y,z\}.
\]
Here $\sigma_i$ and $\sigma_j$ are the Pauli matrices along axis $i$ on the left and axis $j$ on the right. Each entry $T_{ij}$ is the expectation value of the product of the two outcomes for those axes. For unit measurement directions ${\bf a}$ and ${\bf b}$, the local observables are $\sum_i a_i\sigma_i$ and $\sum_j b_j\sigma_j$. Expanding their tensor product gives $P({\bf a},{\bf b})={\bf a}^T T{\bf b}$.

To see which properties of $T$ are independent of the local bases, let $D$ denote the same correlation matrix evaluated in the Schmidt bases of Appendix~\ref{sec:ap2}. In these bases the state has the form $y|\uparrow\downarrow\rangle+z|\downarrow\uparrow\rangle$ with $y,z$ real and $2yz=-C$. Evaluating the Pauli correlations gives
\[
 D=\operatorname{diag}(2yz,2yz,-1)=\operatorname{diag}(-C,-C,-1).
\]
Let $R_L$ and $R_R$ be the three-dimensional rotations taking vector components from the left and right Schmidt frames to the corresponding experimental frames. Then $T=R_L D R_R^T$. Multiplication by these orthogonal matrices preserves singular values. Thus, for every pure two-qubit state of concurrence $C(\theta_n)$, the singular values of its correlation matrix $T$ are $1,C,C$ in any local bases.

Fix a measurement plane $p$ in the experimental frame and choose oriented orthonormal axes $e_1,e_2$ in that plane. Let $\phi_L$ and $\phi_R$ be the angles of ${\bf a}$ and ${\bf b}$ measured from $e_1$ toward $e_2$. At fixed relative angle $\varphi=\phi_L-\phi_R$, rotate each $e_j$ through $-\varphi$ to obtain $f_j$. The two directions can now be written using the same angle $\phi_L$,
\[
 \begin{aligned}
 {\bf a}&=e_1\cos\phi_L+e_2\sin\phi_L,\\
 {\bf b}&=f_1\cos\phi_L+f_2\sin\phi_L.
 \end{aligned}
\]
Let $\bar P_p(\varphi)$ denote the average of $P({\bf a},{\bf b})$ over the common azimuth $\xi=(\phi_L+\phi_R)/2$ in Eq.~(\ref{eq.2.0.7}). Since $\phi_L=\xi+\varphi/2$, averaging over a full turn of $\xi$ gives $\langle\cos^2\phi_L\rangle=\langle\sin^2\phi_L\rangle=1/2$ and $\langle\cos\phi_L\sin\phi_L\rangle=0$. Substitution in ${\bf a}^T T{\bf b}$ gives
\[
 \bar P_p(\varphi)=\tfrac12\sum_{j=1}^2 e_j^T T f_j.
\]
To bound this sum, define $M_p(\varphi)=\sum_{j=1}^2 e_j f_j^T$. This matrix maps $f_j$ to $e_j$ for $j=1,2$ and maps the normal to $p$ to zero, so its singular values are $1,1,0$. For real $n\times n$ matrices $A$ and $B$, von Neumann's trace inequality states that
\[
 |\operatorname{tr}(A^T B)|\leq \sum_{k=1}^n s_k(A)s_k(B),
\]
where $s_k(A)$ and $s_k(B)$ are the $k$th largest singular values of $A$ and $B$, respectively. Applying the inequality to $A=T$ and $B=M_p(\varphi)$ gives
\[
 \begin{aligned}
  2|\bar P_p(\varphi)|&=|\operatorname{tr}(T^T M_p(\varphi))|\\
  &\leq 1\cdot 1+C(\theta_n)\cdot 1+C(\theta_n)\cdot 0=1+C(\theta_n).
 \end{aligned}
\]

To compare with $S_{\rm LI}$, we retain the dependence on the angle difference. Set $m=(\varphi_1+\varphi_2)/2$ and $\delta=(\varphi_1-\varphi_2)/2$. The components of each rotated vector $f_j$ are linear in $\cos\varphi$ and $\sin\varphi$, so the same holds for $\bar P_p(\varphi)$. The angle addition formulas then give
\[
 \bar P_p(\varphi_1)+\bar P_p(\varphi_2)=2\cos\delta\,\bar P_p(m).
\]
The absolute value of this sum is at most $(1+C(\theta_n))|\cos\delta|$ for each plane. Since $S_{\rm QM}$ in Eq.~(\ref{eq.2.0.12}) is the sum of these absolute values for the two measurement planes, $S_{\rm QM}\leq 2(1+C(\theta_n))|\cos\delta|$ for any pair of planes.

It remains to check whether any angle difference can make $S_{\rm LI}-S_{\rm QM}$ negative. Let $\theta_n$ denote the angle between the plane normals. Subtracting the upper bound on $S_{\rm QM}$ from the Leggett bound $S_{\rm LI}$ on the right of Eq.~(\ref{eq.3.1}) gives
\[
\begin{aligned}
 S_{\rm LI}-S_{\rm QM}
 &\geq 4-2(1+C)|\cos\delta|\\[-1pt]
 &\hphantom{{}\geq 4}{}-\tfrac{4}{\pi}\sqrt{1-|\cos\theta_n|}\,|\sin\delta|\\
 &\geq 4-2\sqrt{(1+C)^2+4(1-|\cos\theta_n|)/\pi^2},
\end{aligned}
\]
where the last step follows from Cauchy--Schwarz and $\cos^2\delta+\sin^2\delta=1$. For fixed $\theta_n$, the lower bound on $S_{\rm LI}-S_{\rm QM}$ is nonnegative whenever $C\leq C_0(\theta_n)$, the threshold in Eq.~(\ref{eq.3.6}). The minimum of $C_0(\theta_n)$ over all plane angles is $C_0=C_0(\pi/2)=2\sqrt{1-\pi^{-2}}-1$. Hence $C(\theta_n)\leq C_0$ implies $S_{\rm QM}\leq S_{\rm LI}$ for every choice of settings. At $C(\theta_n)=C_0$, the orthogonal planes and angles of Sec.~\ref{sec:3} give $S_{\rm QM}=S_{\rm LI}$. Consequently, violation requires $C>C_0$.

To confirm this analytic result independently, we also study the problem numerically, i.e., for pure two-qubit states with $C\leq C_0$, no matter what basis is chosen to define the polarizers and what planes are used in the experiment, the LI cannot be violated.
We transform the problem into an optimization problem that can be solved numerically using nonlinear programming.

The objective of the optimization problem is to minimize the concurrence $C$ subject to $S_{\rm LI}<S_{\rm QM}$, so that the LI is violated:
\begin{equation}
\begin{split}
&\left\{\begin{array}{l}
\min _{\substack{\bf x}}f({\bf x})=C^2,\\
{\rm subject\;to\;} g({\bf x})=S_{\rm LI}({\bf x})-S_{\rm QM}({\bf x})<0.\\
\end{array}\right.
\end{split}
\label{eq.4.1}
\end{equation}

We first take ${\bf a}$ and ${\bf b}$ in a plane $p_1$ and ${\bf c}$ and ${\bf d}$ in a plane $p_2$, both orthogonal to the ${\bf x}-{\bf y}$ plane, with the angle between the plane normal and the ${\bf x}$-axis equal to $0$ for $p_1$ and $\theta _n$ for $p_2$. Note that, $p_1$ is just the ${\bf y}$-${\bf z}$ plane.
Once $p_1$ and $p_2$ are chosen, the vectors can be parameterized as ${\bf a},{\bf b}={\bf p}(\phi _{L,R},\tfrac{\pi}{2})$ and ${\bf c},{\bf d}={\bf p}(\phi _{L,R},\tfrac{\pi}{2}+\theta _n)$, where ${\bf p}(\theta, \rho)$ is defined in Eq.~(\ref{eq.2.0.3}) and $0\leq \phi _{L,R}<2\pi$. Eq.~(\ref{eq.2.0.9}) can be written as,
\begin{equation}
\begin{split}
&p_{\bf a, b}^{\pm\pm}(\phi _L,\phi _R)\\ &=\left|\langle f^{\pm} _Lf^{\pm} _R|U_{\rm L}^\dagger(\phi _L,\tfrac{\pi}{2})\otimes U_{\rm R}^\dagger(\phi _R,\tfrac{\pi}{2})|\Psi\rangle \right|^2,\\
&p_{\bf c, d}^{\pm\pm}(\phi _L,\phi _R)\\ &=\left|\langle f^{\pm} _Lf^{\pm} _R|U_{\rm L}^\dagger(\phi _L,\tfrac{\pi}{2}+\theta _n)\otimes U_{\rm R}^\dagger(\phi _R,\tfrac{\pi}{2}+\theta _n)|\Psi\rangle \right|^2.\\
\end{split}
\label{eq.4.2}
\end{equation}

Any two planes whose normals make an angle $\theta _n$ can be obtained by rotating $p_1$ and $p_2$ synchronously. 
Any choice of basis, together with the above-mentioned rotations, can be parameterized by four angles $\theta _r,\rho _r,\theta' _r,\rho' _r$ through the rotation matrix in Eq.~(\ref{eq.2.0.2}), so that for any two planes with normal angle $\theta _n$, $p_{\pm\pm}$ can be written as
\begin{equation}
\begin{split}
&p_{\bf a, b}^{\pm\pm}(\phi _L,\phi _R)\\ &=\left|\langle f^{\pm} _Lf^{\pm} _R|\left(U_{\rm L}^\dagger(\phi _L,\tfrac{\pi}{2})\otimes U_{\rm R}^\dagger(\phi _R,\tfrac{\pi}{2})\right)\right.\\
&\left.\cdot \left(U^r(\theta _r,\rho _r) \otimes U^r(\theta' _r,\rho' _r)\right)|\Psi\rangle \right|^2,\\
&p_{\bf c, d}^{\pm\pm}(\phi _L,\phi _R)\\ &=\left|\langle f^{\pm} _Lf^{\pm} _R|\left(U_{\rm L}^\dagger(\phi _L,\tfrac{\pi}{2}+\theta _n)\otimes U_{\rm R}^\dagger(\phi _R,\tfrac{\pi}{2}+\theta _n)\right)\right.\\
&\left.\cdot \left(U^r(\theta _r,\rho _r) \otimes U^r(\theta' _r,\rho' _r)\right)|\Psi\rangle \right|^2.\\
\end{split}
\label{eq.4.3}
\end{equation}
Writing $|\Psi'\rangle = U^r \otimes U^{r'} |\Psi \rangle$ and parameterizing $|\Psi'\rangle$ as in Eq.~(\ref{eq.ap2.1}), the parameters $\theta _r,\rho _r,\theta' _r,\rho' _r$ are absorbed. Then,
\begin{equation}
\begin{split}
&C^2=\frac{\sin ^2(2 d_1)}{4} \left[2-2 \sin (2 d_2) \sin (2 d_3) \cos (p_2-p_3)\right.\\
&\left.-\cos (2 (d_2-d_3))-\cos (2 (d_2+d_3))\right],\\
&S_{\rm QM}=|S_{\bf a,b}|+|S_{\bf c,d}|,\;\;\;S_{\bf c,d}=P_{\bf c,d}(\varphi _1)+P_{\bf c,d}(\varphi_2),\\
&S_{\bf a,b}=\left.S_{\bf c,d}\right|_{\theta _n=0},\\
&P_{\bf c,d}(\varphi )=\frac{1}{2} \left\{\sin(\varphi)\left[\cos ^2(d_1) \sin (2 d_2) \sin (p_2-\theta_n)\right.\right.\\
&\left.\left.-\sin ^2(d_1) \sin (2 d_3) \sin (p_3-\theta_n)\right.\right.\\
&\left.\left.+\sin (2 d_1) \left(\sin (d_2) \sin (d_3) \sin (p_1+\theta_n)\right.\right.\right.\\
&\left.\left.-\cos (d_2) \cos (d_3) \sin (p_1+p_2-p_3+\theta_n)\right)\right]\\
&-\cos(\varphi)\left[\sin (d_3) \left(\sin ^2(d_1) \sin (d_3)\right.\right.\\
&\left.\left.-\sin (2 d_1) \cos (d_2) \cos (p_1+p_2)\right)\right.\\
&\left.+\sin (2 d_1) \sin (d_2) \cos (d_3) \cos (p_1-p_3+2 \theta_n)\right.\\
&\left.\left.+\cos ^2(d_1) \cos (2 d_2)-\sin ^2(d_1) \cos ^2(d_3)\right]\right\},\\
\end{split}
\label{eq.4.5}
\end{equation}
where $P_{\bf c,d}(\varphi)$ is obtained by rewriting $P({\bf a},{\bf b})$ with ${\bf a},{\bf b}={\bf p}(\phi_{L,R},\tfrac{\pi}{2}+\theta _n)$ and integrating over $\xi$. 
The optimization problem in Eq.~(\ref{eq.4.1}) can be solved with,
\begin{equation}
\begin{split}
&{\bf x}=(d_1,d_2,d_3,p_1,p_2,p_3,\varphi _1,\varphi _2,\theta _n),\\
&g({\bf x})=4-\frac{4}{\pi}\left|\sin \left(\frac{\varphi _1-\varphi _2}{2}\right)\right|\sqrt{1-\cos (\theta _n)}-S_{\rm QM},\\
&0\leq x_{1,\ldots, 8}\leq 2\pi,\;\;\; 0\leq x_{9} \leq \frac{\pi}{2}.
\end{split}
\label{eq.4.7}
\end{equation}
where $S_{\rm QM}$ is defined in Eq.~(\ref{eq.4.5}).

Solving the optimization problem with \verb"SciPy"~\cite{2020SciPy-NMeth}, we find $C_{\rm min}(\theta_n)\approx 0.8960$, which coincides with the $C_0(\theta_n)$ defined in Eq.~(\ref{eq.3.6}) within numerical tolerance.
There are different solutions achieving this minimum; for all solutions we found, $\theta _n=\pi / 2$, $x=w=0$, and $y$ and $z$ are real numbers. 
In this case, $\varphi _1$ and $\varphi _2$ are just the solutions of Eq.~(\ref{eq.3.5}) with $X=1+C_0$ and $Y=0$, and $y$ and $z$ are one of the four solutions of the equations $2yz=-C_0(\theta_n)$ and $y^2+z^2=1$.
For fixed $0<\theta _n\neq \pi/2$, $C_{\rm min}(\theta_n)$ also follows Eq.~(\ref{eq.3.6}) numerically.
We conclude that $C(\theta_n)>C_0(\theta_n)$ is a necessary condition for the violation of the LI, since for any two-qubit pure state in Eq.~(\ref{eq.2.0.10}) no smaller $C(\theta_n)$ allows a violation.

\section{\label{sec:5}The case of cone-LI}

The requirement on the concurrence appears to be largely independent of the form of the LI.
In Ref.~\cite{Shi:2019mlf}, the case in which the polarizer vectors cannot be accommodated in two planes was studied, and a `cone-LI' was proposed for the case in which one of the vectors lies in a plane while the other lies on the surface of a cone.
It can be shown that a minimal concurrence is also required in this case.

\begin{figure}
\centering
\includegraphics[width=0.7\hsize]{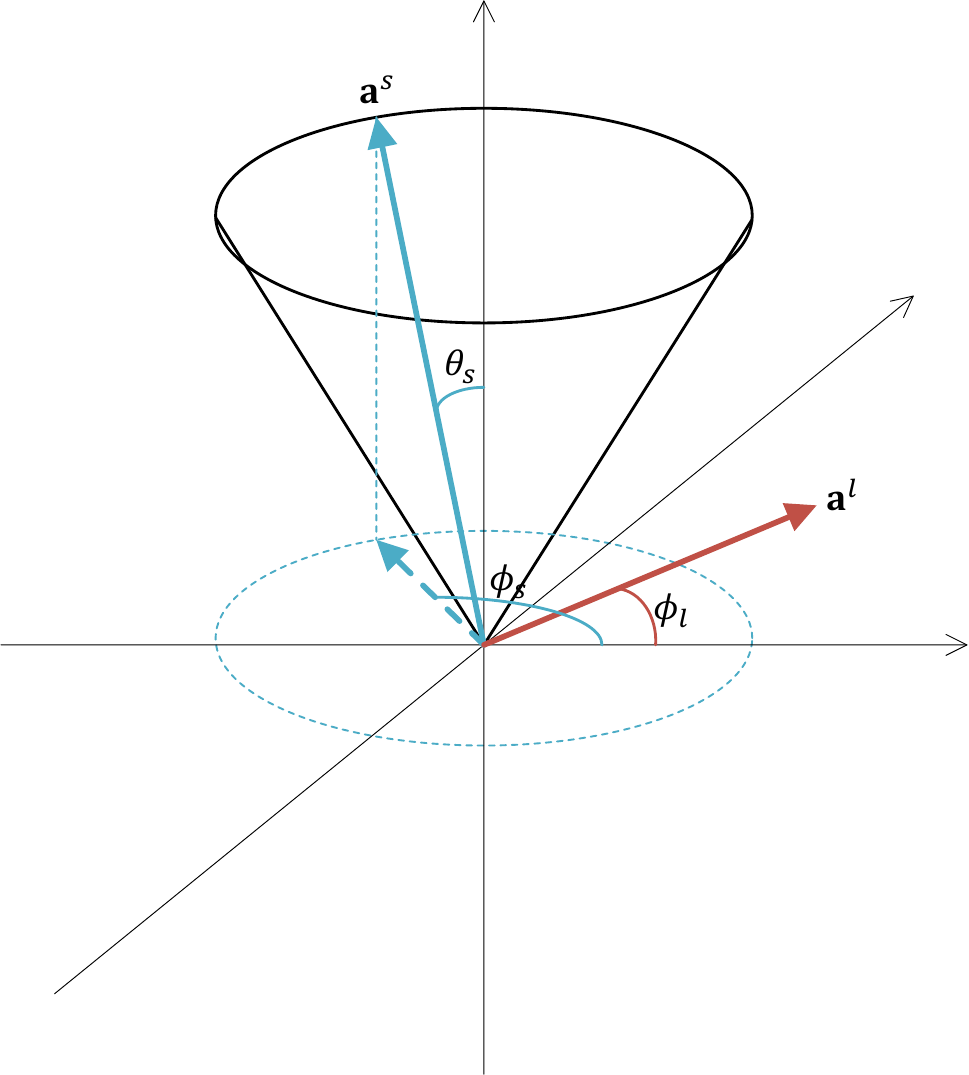}
\caption{\label{Fig:figcone} Geometric representation of  ${\bf a}^s(\theta _s,\phi _s)$ and ${\bf a}^l(\phi _l)$.}
\end{figure}

We denote the polarizer vectors as
\begin{equation}
\begin{split}
&{\bf a}^l(\phi _l) = \left(\cos \phi _l, \sin \phi_l,0\right)\\
&{\bf a}^s(\theta _s, \phi _s) = \left(\sin \theta _s \cos \phi _s, \sin \theta _s \sin \phi_s, \cos \theta _s\right)\\
\end{split}
\label{eq.5.1}
\end{equation}
The geometric representation of ${\bf a}^s(\theta _s,\phi _s)$ is shown in Fig.~\ref{Fig:figcone}.
The correlation functions of the two polarizers are denoted as $E^{ss}$, $E^{sl}$ and $E^{ll}$ when the two vectors are ${\bf a}^s,{\bf b}^s$, ${\bf a}^s,{\bf b}^l$ and ${\bf a}^l,{\bf b}^l$, respectively.
The combinations of the correlation functions considered are defined as
\begin{equation}
\begin{split}
&E^{\pm}({\bf a},{\bf b}) = E({\bf a},{\bf b})+E({\bf b},\pm {\bf b})\\
\end{split}
\label{eq.5.2}
\end{equation}
Note that, the second correlation function on the right-hand-side of Eq.~(\ref{eq.5.2}) is $E^{ll}$ for $E_{sl}^{\pm}$.

One of the cone-LIs is~(see Ref.~\cite{Shi:2019mlf} and Appendix~\ref{sec:ap3}),
\begin{equation}
\begin{split}
&\hat{E}^{-}_{sl }(\varphi _1)+\frac{\pi \cos(\theta _s)}{4\cos(\frac{\varphi _2}{2})}\hat{E}^{-}_{ll }(\varphi _2)\\
&\leq 2\left(1+\frac{\pi \cos(\theta _s)}{4\cos(\frac{\varphi _2}{2})}\right)-\cos(\theta _s),\\
\end{split}
\label{eq.5.3}
\end{equation}
where $E(\varphi)=E({\bf a}, {\bf b})$ with $\varphi$ the difference between the azimuthal angles of ${\bf a}$ and ${\bf b}$~($\phi_{l,s}$ in Eq.~(\ref{eq.5.1})).

To find the minimal concurrence required to violate the cone-LIs, we need the QM predictions. For the special two-qubit pure state in Eq.~(\ref{eq.3.2}),
\begin{equation}
\begin{split}
&\hat{E}^{\pm}_{sl }(\varphi )= 2yz\left(\cos (\varphi) \sin(\theta _s)\pm 1\right),\\
&\hat{E}^{\pm}_{ll }(\varphi )= 2yz\left(\cos (\varphi) \pm 1\right),\\
\end{split}
\label{eq.5.4}
\end{equation}

Note that the coefficient of $\cos(\varphi _1)$ is less than or equal to zero; therefore, the left-hand side of Eq.~(\ref{eq.5.3}) is maximized at $\varphi_1 =\pi$, and Eq.~(\ref{eq.5.3}) becomes
\begin{equation}
\begin{split}
&2yz\left(-1-\sin(\theta _s)\right)+\frac{\pi \cos(\theta _s)}{4\cos(\frac{\varphi _2}{2})}\hat{E}^{-}_{ll }(\varphi _2)\\
&\leq 2\left(1+\frac{\pi \cos(\theta _s)}{4\cos(\frac{\varphi _2}{2})}\right)-\cos(\theta _s).\\
\end{split}
\label{eq.5.5}
\end{equation}

With $C=-2yz$, Eq.~(\ref{eq.5.5}) has the form,
\begin{equation}
\begin{split}
&c_1\cos(\varphi _2) + c_2\cos(\frac{\varphi_2}{2})+c_3 \leq 0.\\
\end{split}
\label{eq.5.6}
\end{equation}
where,
\begin{equation}
\begin{split}
&c_1=-C \pi  \cos(\theta_s),\\
&c_2=4 \cos(\theta_s) +4  C (1+\sin(\theta_s))-8,\\
&c_3=-2 \pi  \cos(\theta_s) (1-\frac{C}{2}),\\
\end{split}
\label{eq.5.7}
\end{equation}

\begin{figure}
\centering
\includegraphics[width=0.7\hsize]{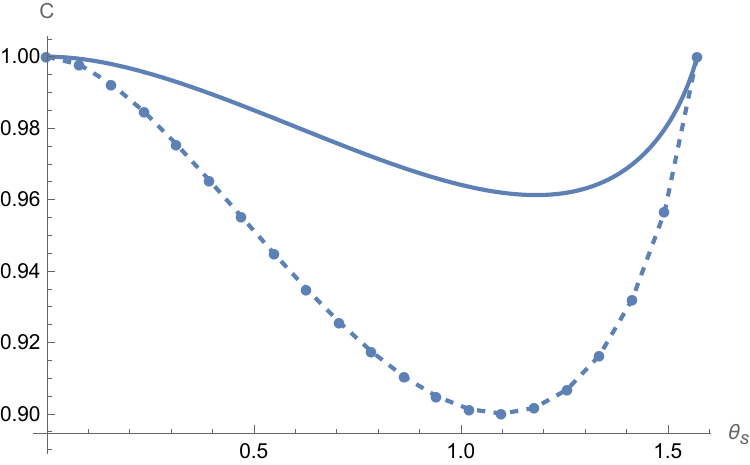}
\caption{\label{Fig:concurrence12}The sufficient condition for the minimal concurrence required for the first and second inequalities for different $\theta _s$ in Eq.~(\ref{eq.5.8})~(the solid line), and the numerical results of the necessary condition for the minimal concurrence required~(the dashed line).}
\end{figure}
The extremum of $c_1\cos (\varphi _2)+c_2\cos (\varphi _2/2)+c_3$ is attained at $\varphi _2 = 2\tan^{-1}\left(\sqrt{16c_1^2-c_2^2}/c_2\right)$, giving $-c_1-\frac{c_2^2}{8c_1}+c_3$, which means that the cone-LI can be violated if the concurrence satisfies the following inequality,
\begin{widetext}
\begin{equation}
\begin{split}
&C>C_{CLI_{1}}(\theta _s)\\
&C_{CLI_{1}}(\theta _s)=\frac{1}{2 \left((\sin (\theta _s)+1)^2+\pi ^2 \cos ^2(\theta _s)\right)}\left\{4 (\sin (\theta _s)+1)+\cos (\theta _s) \left[-2 (\sin (\theta _s)+1)\right.\right.\\
&\left.\left.+\pi  \left(\pi  \cos (\theta _s)+\sqrt{8 \sin (\theta _s)+\cos (\theta _s) \left(-4 \sin (\theta _s)+\left(\pi ^2-4\right) \cos (\theta _s)+12\right)-8}\right)\right]\right\}.\\
\end{split}
\label{eq.5.8}
\end{equation}
\end{widetext}
The minimum of Eq.~(\ref{eq.5.8}) is attained at $\theta_s=1.1821$, giving $C>C_{CLI_{1,2}}(\theta _s=1.1821)=0.9613$.
The result in Eq.~(\ref{eq.5.8}) is shown in Fig.~\ref{Fig:concurrence12}.
Since for all pure two-qubit states in Eq.~(\ref{eq.2.0.10}) one can always find a basis such that $w=x=0$ and $yz\leq0$, Eq.~(\ref{eq.5.8}) gives a sufficient condition for all pure two-qubit states.

As in the previous section, the necessary condition on the concurrence can be transformed into an optimization problem. 
It turns out that in the optimal case there is a nonzero phase between $y$ and $z$, which complicates the analytical treatment, so only numerical results are obtained.
For different $\theta _s$, the necessary condition is shown as the dashed lines in Fig.~\ref{Fig:concurrence12}.
The minimal concurrence required is $C=0.90004$ when $\theta _s = 1.09711$.
The other two cone LIs are discussed in Appendix~\ref{sec:ap3}.
The cone-LIs are slightly more difficult to violate than the LI.

\section{\label{sec:6}Conclusions}

The LI provides a stringent test of quantum correlations beyond local hidden-variable models and highlights the role of underlying assumptions such as objectivity rather than locality~\cite{LeggettInequality}. 
In this work, we generalized the LI from two orthogonal measurement planes to two arbitrary planes  with angle $\theta_n$ and performed a systematic analysis of its violation for general pure two-qubit states.  Therefore  the original LI  is the special case with $\theta_n=\pi/2$, and the  case of  parallel plane is  the special case with $\theta_n=0$. 
We find that, in contrast to the CHSHI, which can be violated by any entangled pure two-qubit state, the LI can only be violated when the concurrence exceeds a finite threshold $C_0(\theta_n)$ defined in Eq.~(\ref{eq.3.6}).  $C_0(\theta_n)$  as  $\theta_n$ decreases, so LI in the orthogonal case is   easiest to violate while LI in the parallel case is impossible to violate as $C_0(0)=1$, which is impossible to be exceeded.  Now we understand why Leggett inequality was discovered in the case of orthogonal planes. 

Below this threshold $C_0(\theta_n)$, no choice of 
measurement bases or geometries can produce a violation, even though the states are entangled. This is consistent with the recent experiment of Ref.~\cite{Zhang:2024}, where violations of Leggett-type inequalities were observed for nonmaximally entangled states with concurrence $C=0.95$ and $C=0.9$, both above our threshold $C_0\approx 0.8960$.

This result reveals a qualitative difference between distinct regimes of entanglement. 
For $C(\theta_n) < C_0(\theta_n)$, entangled pure two-qubit states, although nonlocal in the Bell sense, do not violate the LI, i.e., they cannot be excluded by the LI within the class of CN models; whether an explicit CN model can be constructed for these states remains an interesting open question. In contrast, for $C(\theta_n) > C_0(\theta_n)$, entangled states necessarily violate the LI, showing that no such description is possible. 
This demonstrates that nonlocality alone provides only a partial understanding of quantum correlations, and that objectivity becomes essential in the strongly entangled regime. We also note that the present analysis is restricted to pure states; for mixed states, the correlation function no longer determines the concurrence, so the condition for violating the LI will in general depend on more than $C$ alone. The extension to mixed states is left for future work.

Our conclusions can also inform experiments in which maximally entangled Bell states are difficult to realize. 
One example is high-energy physics~(HEP), where the LI~\cite{Khan:2020seu} and schemes based on the LI for the exclusion of LHVMs~\cite{Shi:2019kjf} have been discussed. 
However, existing discussions of baryon spin entanglement focus on baryon-antibaryon pairs from the (pseudo)scalar $\eta _c$ and $\chi_{c0}$ channels, whereas at BESIII, for example, the dominant baryon-antibaryon pairs come from the $J/\psi$ channel~\cite{BESIII:2012ion,BESIII:2017kqw}.
Only the singlet Bell state is spherically symmetric, and a vector particle such as $J/\psi$ decays into a baryon-antibaryon pair in spin-triplet states; after averaging over the polarizations of the produced vector particle, the spin state is in general mixed and not maximally entangled, with its concurrence determined by the decay amplitudes.  Though the LI in a mixed state is yet to be investigated, the relatively large concurrence even in pure states required by the LI   makes its verification in the $J/\psi$ channel more demanding, and whether the threshold can be reached should be assessed quantitatively with the measured decay parameters.

We also find that the concurrence requirement is universal for Leggett-type inequalities. Even if the form of the LI is changed, for example to the cone-LI, a concurrence threshold not significantly different from $0.8960$ is still required. 
Furthermore, the requirement that the polarizer vectors do not all lie in a single plane is also universal. 
This explains the conclusion of Ref.~\cite{Shi:2019mlf} that indirect CP violation is necessary to violate the cone-LI: only indirect CP violation provides a $0<\theta_s<\pi/2$, which is precisely what is required to violate the cone-LIs. 
The geometric or topological mechanisms underlying LI's requirement for concurrence remain to be further explored.

\begin{acknowledgments} 
Jichong Yang acknowledges the support of  National Natural Science Foundation of China
under Grants Nos. 11875157 and 12147214, and  the Natural Science Foundation of the Liaoning Scientific Committee No. LJKMZ20221431.
Yu Shi acknowledges the support of  National Natural Science Foundation of China under Grants Nos. T2241005 and 12075059 as well as the start-up funding of USTC. 
\end{acknowledgments}

\appendix

\section{\label{sec:ap1}The case with two arbitrary planes}

\begin{figure}
\includegraphics[width=\linewidth]{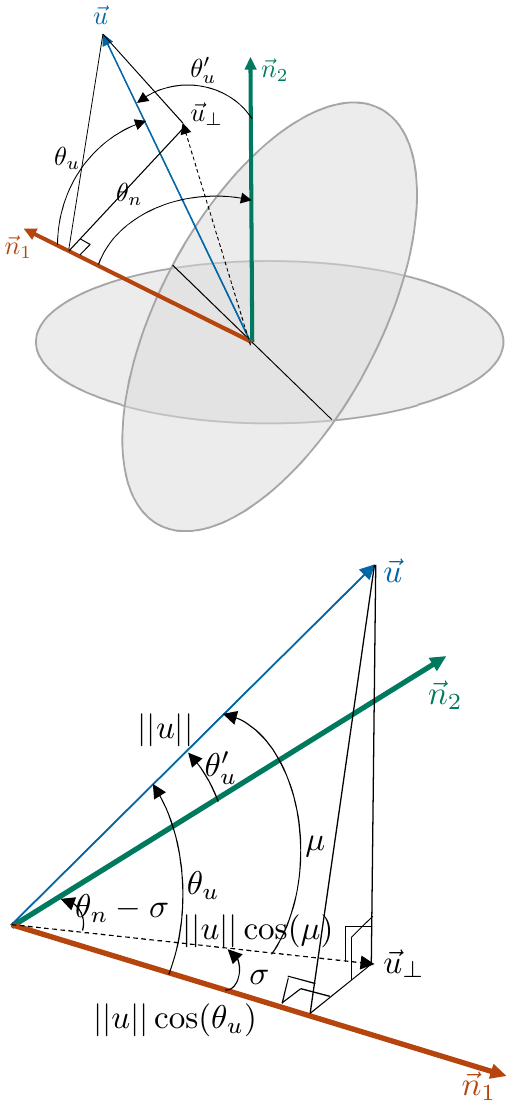}
\caption{\label{Fig:newfig2} Diagram of the definition of angle $\mu$ and $\sigma$ in Eq.~(\ref{eq.ap.4}). ${\bf u}_{\bot}$ is the projection of ${\bf u}$ on the plane spanned by ${\bf n}_1$ and ${\bf n}_2$. The angle between ${\bf u}$ and ${\bf u}_{\bot}$ is denoted as $\mu$, the angle between ${\bf n}_1$ and ${\bf u}_{\bot}$ is denoted as $\sigma$, thus the angle between ${\bf n}_2$ and ${\bf u}_{\bot}$ is $\theta_n - \sigma$.}
\end{figure}
One can generalize the LI to two non-orthogonal planes. 
Denote the normals of the planes ${\bf a}$-${\bf b}$ and ${\bf c}$-${\bf d}$ as ${\bf n}_1$ and ${\bf n}_2$, and the angle between ${\bf n}_1$ and ${\bf n}_2$ as $\theta _n$, which is depicted in Fig.~\ref{Fig:newfig2}. We start from Eq.~(36) of the supplemental information of Ref.~\cite{LeggettInequalityExp},
\begin{equation}
\begin{split}
&|P({\bf a}_1,{\bf b}_1)+P({\bf a}_2,{\bf b}_2)|+|P({\bf a}_3,{\bf b}_3)+P({\bf a}_4,{\bf b}_4)|\\
&\leq 4-\frac{2\sqrt{2}}{\pi}|\sin (\frac{\varphi_1-\varphi _2}{2})|\\
&\times \int _0^{\pi}\sin (\theta_u)d\theta _u \int _0^{\pi}\sin (\theta_v)d\theta _v F(\theta _u,\theta _v)\\
&\times \left(\sqrt{\sin^2(\theta_u)+\sin^2(\theta_v)}+\sqrt{\sin^2(\theta_u ')+\sin^2(\theta_v ')}\right),
\end{split}
\label{eq.ap.1}
\end{equation}
where $\theta _u$ is the angle between ${\bf u}$ and ${\bf n}_1$, $\theta _v$ is the angle between ${\bf v}$ and ${\bf n}_1$, $\theta _u'$ is the angle between ${\bf u}$ and ${\bf n}_2$, $\theta _v'$ is the angle between ${\bf v}$ and ${\bf n}_2$.

The projection of ${\bf u}$ on the plane spanned by ${\bf n}_1$ and ${\bf n}_2$ is denoted as ${\bf u}_{\bot}$. The angle between ${\bf u}$ and ${\bf u}_{\bot}$ is denoted as $\mu$, the angle between ${\bf n}_1$ and ${\bf u}_{\bot}$ is denoted as $\sigma$, as shown in Fig.~\ref{Fig:newfig2}.  For $\cos (\mu)\neq 0$, we find $\cos (\sigma)=\cos (\theta _u) / \cos (\mu)$, therefore,
\begin{equation}
\begin{split}
&\sin^2 (\theta _u)=1-\cos ^2 (\mu)\cos^2(\sigma)\geq \sin^2(\sigma).\\
\end{split}
\label{eq.ap.2}
\end{equation}
For $\cos (\mu)=0$, the inequality in Eq.~(\ref{eq.ap.2}) also holds. 
The case of $\theta _u'$ is similar to $\theta _u$, and we find $\sin^2 (\theta _u')\geq \min_{\pm}\sin^2(\theta _n\pm\sigma)$; as a consequence,
\begin{equation}
\begin{split}
&\sin^2 (\theta _u)+\sin^2 (\theta _u')\geq  \sin ^2 (\sigma)+\min_{\pm}\sin ^2 (\theta _n\pm\sigma)\\
&=\min_{\pm}\bigl[1-\cos (\theta _n)\cos (2\sigma \pm\theta _n)\bigr]\geq 1-|\cos (\theta _n)|.
\end{split}
\label{eq.ap.3}
\end{equation}
The same relation also holds for ${\bf v}$.
Using $\sqrt{(x_1+x_2)^2+(y_1+y_2)^2}\leq \sqrt{x_1^2+y_1^2}+\sqrt{x_2^2+y_2^2}$ with $x_1=|\sin (\theta _u)|$, $y_1=|\sin (\theta _v)|$, $x_2=|\sin (\theta _u')|$, and $y_2=|\sin (\theta _v')|$,
\begin{equation}
\begin{split}
&\sqrt{\sin^2(\theta_u)+\sin^2(\theta_v)}+\sqrt{\sin^2(\theta_u ')+\sin^2(\theta_v ')}\\
&\geq \sqrt{(\sin^2 (\theta _u)+\sin^2(\theta _u'))+(\sin^2 (\theta _v)+\sin^2(\theta _v'))}\\
&\geq \sqrt{2}\sqrt{1-\left|\cos (\theta _n)\right|},\\
\end{split}
\label{eq.ap.4}
\end{equation}
then Eq.~(\ref{eq.ap.1}) becomes,
\begin{equation}
\begin{split}
&|P_{\bf a,b}(\varphi _1)+P_{\bf a,b}(\varphi_2)|+|P_{\bf c,d}(\varphi _1)+P_{\bf c,d}(\varphi _2)|\\
&\leq 4-\frac{4}{\pi}\left|\sin (\frac{\varphi_1-\varphi _2}{2})\right|\sqrt{1-|\cos (\theta_n)|}.\\
\end{split}
\label{eq.ap.5}
\end{equation}
When $\theta_n = \pi / 2$, Eq.~(\ref{eq.ap.5}) becomes Eq.~(\ref{eq.2.0.6}). 
In the following, we always refer to Eq.~(\ref{eq.ap.5}) as the LI, and $S_{\rm LI}$ denotes its right-hand side.

\section{\label{sec:ap2}The transform of basis}

It can be shown that for any two-qubit pure state $|\Psi\rangle$, one can always find a basis~(or equivalently single-qubit gates) such that $|\Psi\rangle=y|\uparrow \downarrow \rangle + z |\downarrow \uparrow\rangle$ with $y,z\in \mathbb{R}$ and $yz\leq 0$. Let $|\Psi\rangle$ be any pure two-qubit state~(Eq.~(\ref{eq.2.0.10})) parameterized as
\begin{equation}
\begin{split}
&x=\cos (d_1)\sin (d_2)e^{ip_1},\\
&z=\cos (d_1)\cos (d_2)e^{i(p_1+p_2)},\\
\end{split}
\quad
\begin{split}
&y=\sin (d_1)\sin (d_3),\\
&w=\sin (d_1)\cos (d_3)e^{ip_3}.\\
\end{split}
\label{eq.ap2.1}
\end{equation}
We can choose the single qubit gates as,
\begin{equation}
\begin{split}
&U_L\otimes U_R = \begin{pmatrix} -e^{i(p_3+\pi)}\sin(d_3) & \cos(d_3)\\
-e^{i(p_3+\pi+p_c)}\cos(d_3) & -e^{i p_c}\sin(d_3) \end{pmatrix}\\
&\otimes \begin{pmatrix} e^{ip_a} & 0 \\ 0 & e^{i(p_b-p_3)}\end{pmatrix},\\
\end{split}
\label{eq.ap2.2}
\end{equation}
where,
\begin{equation}
\begin{split}
&p_a=-a_x-p_1,\;\;p_b=\arg\left(\sin(d_1)\right),\;\;p_c=a_x-a_z,\\
&a_x=\arg \left[\cos (d_1) \left(e^{i p_2} \cos (d_2) \cos (d_3)\right.\right.\\&\left.\left.+e^{i p_3} \sin (d_2) \sin (d_3)\right)\right],\\
&a_z=\arg \left[\cos (d_1) \left(e^{i p_3} \sin (d_2) \cos (d_3)\right.\right.\\&\left.\left.-e^{i p_2} \cos (d_2) \sin (d_3)\right)\right],\\
\end{split}
\label{eq.ap2.3}
\end{equation}
and $|\Psi\rangle$ becomes $|\Psi \rangle = x'|\uparrow ' _L \uparrow '_R\rangle +y'|\uparrow '_L\downarrow ' _R\rangle+z'|\downarrow ' _L\uparrow '_R\rangle +w'|\downarrow ' _L \downarrow '_R\rangle$ with,
\begin{equation}
\begin{split}
&x'=\cos (d_1) e^{i (p_1+p_a)} \left(e^{i p_2} \cos (d_2) \cos (d_3)\right.\\&\left.+e^{i p_3} \sin (d_2) \sin (d_3)\right),\\
&z'=\cos (d_1) e^{i (p_1+p_a+p_c)} \left(e^{i p_3} \sin (d_2) \cos (d_3)\right.\\&\left.-e^{i p_2} \cos (d_2) \sin (d_3)\right),\\
&y'=e^{-i p_b} \sin (d_1),\;\;\;w'=0.\\
\end{split}
\label{eq.ap2.4}
\end{equation}
We have now found a basis such that $w'=0$ and $x'$, $y'$ and $z'$ are non-negative real numbers. A further rotation with
\begin{equation}
\begin{split}
&U_L\otimes U_R = \begin{pmatrix}\cos(s) & -\sin(s) \\ e^{ip_z'} \sin(s) & e^{ip_z'}\cos(s) \end{pmatrix} \\
&\otimes \begin{pmatrix}\cos(t) & -\sin(t) \\ \sin(t) & \cos(t) \end{pmatrix},\\
\end{split}
\label{eq.ap2.5}
\end{equation}
with,
\begin{equation}
\begin{split}
&s=\tan ^{-1}\left(\frac{1-2 {z'}^2+\sqrt{1-4 {y'}^2 {z'}^2}}{2 x' z'}\right),\\
&t=\tan ^{-1}\left(\frac{1-2 {y'}^2-\sqrt{1-4 {y'}^2 {z'}^2}}{2 x' y'}\right),
\end{split}
\label{eq.ap2.6}
\end{equation}
one can verify that in this basis $|\Psi\rangle$ can be written as $|\Psi \rangle = y'' |\uparrow '' _L\rangle |\downarrow '' _R\rangle +z''|\downarrow '' _L\rangle |\uparrow '' _R\rangle$ with,
\begin{equation}
\begin{split}
&y''=\cos (s) (x' \sin (t)+y' \cos (t))-z' \sin (s) \sin (t),\\
&z''=e^{i p_z'} (\sin (s) (x' \cos (t)-y' \sin (t))+z' \cos (s) \cos (t)),
\end{split}
\label{eq.ap2.7}
\end{equation}
where the phase $p_z'$ can always be chosen such that $y'' z'' \leq0$, and therefore $C=-2y'' z''$.

\section{\label{sec:ap3}Other cone LIs}

The cone-LIs in Ref.~\cite{Shi:2019mlf} are,
\begin{equation}
\begin{split}
&\hat{E}^{-}_{sl }(\varphi _1)+\frac{\pi \cos (\theta _{1}) L_1(\theta_s,\varphi _1)}{4\cos(\frac{\varphi _2}{2})}\hat{E}^{-}_{ll }(\varphi _2)\\
&\leq 2\left(1+\frac{\pi \cos (\theta _{1}) L_1(\theta_s,\varphi _1)}{4\cos(\frac{\varphi _2}{2})}\right)-\cos (\theta _{1})L_1(\theta_s,\varphi _1),\\
&\hat{E}^+_{sl}(\varphi _1)+\frac{\pi \cos (\theta _{2}) L_2(\theta_s,\varphi _1)}{4\left|\sin(\frac{\varphi _2}{2})\right|}\hat{E}^+_{ll }(\varphi _2)\\
&\geq -2\left(1+\frac{\pi \cos (\theta _{2}) L_2(\theta_s,\varphi _1)}{4\left|\sin(\frac{\varphi _2}{2})\right|}\right)+\cos (\theta _2)L_2(\theta_s,\varphi _1).\\
&\hat{E}^+_{sl }(\varphi _1)+\frac{\pi \cos (\theta _{2}) L_2(\theta_s,\varphi _1)}{4\sin(\theta _s)\left|\sin(\frac{\varphi _2}{2})\right|}\hat{E}^+_{ss }(\varphi _2)\\
&\geq -2\left(1+\frac{\pi \cos (\theta _{2}) L_2(\theta_s,\varphi _1)}{4\sin(\theta _s)\left|\sin(\frac{\varphi _2}{2})\right|}\right)+\cos (\theta _2)L_2(\theta_s,\varphi _1).\\
\end{split}
\label{eq.ap3.1}
\end{equation}
where,
\begin{equation}
\begin{split}
&L_1(\theta_s,\varphi)=\sqrt{2+2\cos(\varphi)\sin (\theta _s)}\\
&\theta _{1}=\cos ^{-1}\frac{\cos (\theta _s)}{\sqrt{2+2\cos (\varphi)\sin (\theta _s)}},\\
&L_2(\theta_s,\varphi)=\sqrt{2-2\cos(\varphi)\sin (\theta _s)}\\
&\theta _{2}=\cos ^{-1}\frac{\cos (\theta _s)}{\sqrt{2-2\cos (\varphi)\sin (\theta _s)}}.\\
\end{split}
\label{eq.ap3.2}
\end{equation}
Note that, $L_1\cos(\theta _1)=L_2\cos(\theta _2)=\cos(\theta _s)$. For simplicity, we consider $-\pi \leq \varphi_{1,2}\leq \pi$, 
such that $\cos(\varphi/2)\geq 0$ and $\lvert\sin(\varphi/2)\rvert\geq 0$, the cone LIs in Eq.~(\ref{eq.ap3.1}) become,
\begin{equation}
\begin{split}
&\hat{E}^{-}_{sl }(\varphi _1)+\frac{\pi \cos(\theta _s)}{4\cos(\frac{\varphi _2}{2})}\hat{E}^{-}_{ll }(\varphi _2)\\
&\leq 2\left(1+\frac{\pi \cos(\theta _s)}{4\cos(\frac{\varphi _2}{2})}\right)-\cos(\theta _s),\\
&\hat{E}^+_{sl}(\varphi _1)+\frac{\pi \cos(\theta _s)}{4\left|\sin(\frac{\varphi _2}{2})\right|}\hat{E}^+_{ll }(\varphi _2)\\
&\geq -2\left(1+\frac{\pi \cos(\theta _s)}{4\left|\sin(\frac{\varphi _2}{2})\right|}\right)+\cos(\theta _s).\\
&\hat{E}^+_{sl }(\varphi _1)+\frac{\pi \cos(\theta _s)}{4\sin(\theta _s)\left|\sin(\frac{\varphi _2}{2})\right|}\hat{E}^+_{ss }(\varphi _2)\\
&\geq -2\left(1+\frac{\pi \cos(\theta _s)}{4\sin(\theta _s)\left|\sin(\frac{\varphi _2}{2})\right|}\right)+\cos(\theta _s).\\
\end{split}
\label{eq.ap3.3}
\end{equation}

In addition to the QM predictions of the two correlation functions in Eq.~(\ref{eq.5.4}), another one is necessary for the third cone-LI,
\begin{equation}
\begin{split}
&\hat{E}^{+}_{ss }(\varphi )=2 yz \sin (\theta _s) (\sin (\theta _s) \cos (\varphi)+\sin\theta_s)-2\cos ^2(\theta _s),\\
\end{split}
\label{eq.ap3.4}
\end{equation}

Note that in all cases the coefficient of $\cos(\varphi _1)$ is less than or equal to zero; therefore, for the three inequalities, the largest~(smallest) left-hand side is attained at $\varphi_1 =\pi, 0, 0$, respectively. Apart from the inequality in Eq.~(\ref{eq.5.5}), the second and third inequalities become
\begin{equation}
\begin{split}
&2yz\left(1+\sin(\theta _s)\right)+\frac{\pi \cos(\theta _s)}{4\left|\sin(\frac{\varphi _2}{2})\right|}\hat{E}^+_{ll }(\varphi _2)\\
&\geq -2\left(1+\frac{\pi \cos(\theta _s)}{4\left|\sin(\frac{\varphi _2}{2})\right|}\right)+\cos(\theta _s).\\
&2yz\left(1+\sin(\theta _s)\right)+\frac{\pi \cos(\theta _s)}{4\sin(\theta _s)\left|\sin(\frac{\varphi _2}{2})\right|}\hat{E}^+_{ss }(\varphi _2)\\
&\geq -2\left(1+\frac{\pi \cos(\theta _s)}{4\sin(\theta _s)\left|\sin(\frac{\varphi _2}{2})\right|}\right)+\cos(\theta _s).\\
\end{split}
\label{eq.ap3.5}
\end{equation}

\begin{figure}
\centering
\includegraphics[width=0.7\hsize]{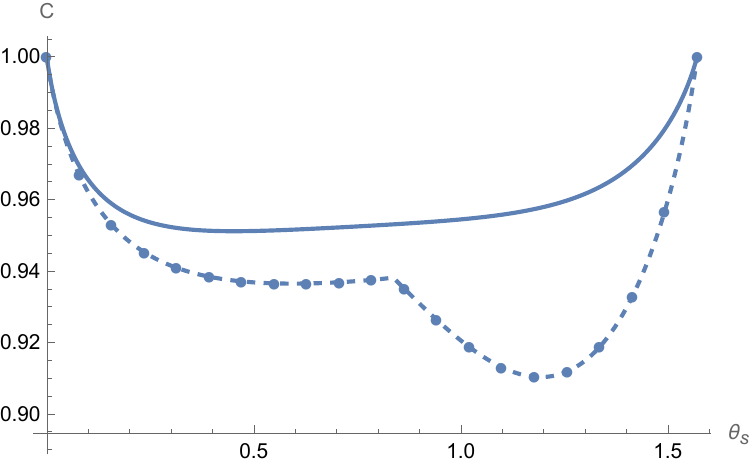}
\caption{\label{Fig:concurrence3}The sufficient condition for the minimal concurrence required for the third inequality for different $\theta _s$ in Eq.~(\ref{eq.ap3.8})~(the solid line), and the numerical results of the necessary condition for the minimal concurrence required~(the dashed line).}
\end{figure}

For the third inequality, since it is symmetric under $\varphi _2\to -\varphi _2$, we consider the case $0\leq \varphi_2 \leq \pi$.
Then, the second and third inequalities have the form
\begin{equation}
\begin{split}
&c_1\cos(\varphi _2) + c_2\sin(\frac{\varphi_2}{2})+c_3\geq 0,
\end{split}
\label{eq.ap3.6}
\end{equation}
where for the second inequality, $c_{1,2,3}$ are $(c_1,-c_2,-c_3)$ in the notation of Eq.~(\ref{eq.5.7}), while for the third inequality,
\begin{equation}
\begin{split}
&c_1=-C \pi  \sin^2(\theta_s)\cos(\theta_s),\\
&c_2=\sin(\theta _s)\left(-4 \cos(\theta_s) -4  C (1+\sin(\theta_s))+8\right),\\
&c_3= \pi  \cos(\theta_s)\left((2-C)\sin^2\theta_s\right) ,\\
\end{split}
\label{eq.ap3.7}
\end{equation}
The extremum of $c_1\cos(\varphi _2) + c_2\sin(\frac{\varphi_2}{2})+c_3$ is $c_1+\frac{c_2^2}{8c_1}+c_3$,
attained when $\sin(\varphi_2/2)=c_2/(4c_1)\in(0,1]$, otherwise one must check the endpoints; it can then be found that the second inequality gives the same result as the first one.
For the third inequality, the result is,
\begin{widetext}
\begin{equation}
\begin{split}
&C>C_{CLI_3}(\theta_s)\\
&C_{CLI_3}(\theta_s)=\frac{1}{2 (\sin (\theta_s)+1)
\left(\sin (\theta_s) \left(\pi ^2 2\sin(\theta_s)(1-\sin(\theta_s))+2\right)+2\right)}\left\{8 (\sin (\theta_s)+1)-4 (\sin (\theta_s)+1) \cos (\theta_s)\right.\\
&\left.+\pi  \cos (\theta_s)
\left[\sqrt{C'_{CLI_3}}-2\pi  \cos ^3(\theta_s)+2 \pi  \cos (\theta_s)\right]\right\},\\
&C'_{CLI_3}=\left(2\cos ^2(\theta_s)-2\right) \left[\cos (\theta_s) \left(\pi ^2 \cos (\theta_s) \left(2\cos ^2(\theta_s)-2\right)+8\right)-16\right]\\
&-8 \sin ^2(\theta_s) (\cos (\theta_s)-2)^2+8 \sin (\theta_s) (\cos (\theta_s)-2) \sin(\theta_s)(2-\cos(\theta_s)-2\sin(\theta_s)).\\
\end{split}
\label{eq.ap3.8}
\end{equation}
\end{widetext}

The minimum of Eq.~(\ref{eq.ap3.8}) is attained at $\theta_s=0.45176$, giving $C>C_{CLI_3}(\theta_s=0.45176)=0.95113$.
Moreover, unlike the case of Eq.~(\ref{eq.5.8}), where the minimal concurrence can be found for $0<\theta _s <\pi/2$,
for Eq.~(\ref{eq.ap3.8}) the condition $C_{CLI_3}(\theta_s)< 1$ requires $0<\theta_s<\pi/2$, since $\sin(\theta_s)+\cos(\theta_s)>1$ throughout this interval. Note, however, that this holds only for the sufficient condition.
The result in Eq.~(\ref{eq.ap3.8}) is shown in Fig.~\ref{Fig:concurrence3}.
Using numerical methods, the necessary condition can also be found for the third cone-LI:
it can be violated when $0<\theta_s<\pi/2$, and the minimal concurrence required is $C=0.91028$ at $\theta _s = 1.19320$.

\bibliography{concurrence}

@article{Einstein:1935rr,
    author = "Einstein, Albert and Podolsky, Boris and Rosen, Nathan",
    title = "{Can quantum mechanical description of physical reality be considered complete?}",
    doi = "10.1103/PhysRev.47.777",
    journal = "Phys. Rev.",
    volume = "47",
    pages = "777--780",
    year = "1935"
}

@article{Bohm:1951xw,
    author = "Bohm, David",
    title = "{A Suggested interpretation of the quantum theory in terms of hidden variables. 1.}",
    doi = "10.1103/PhysRev.85.166",
    journal = "Phys. Rev.",
    volume = "85",
    pages = "166--179",
    year = "1952"
}

@article{Bohm:1951xx,
    author = "Bohm, David",
    title = "{A Suggested interpretation of the quantum theory in terms of hidden variables. 2.}",
    doi = "10.1103/PhysRev.85.180",
    journal = "Phys. Rev.",
    volume = "85",
    pages = "180--193",
    year = "1952"
}

@article{Bell:1964kc,
    author = "Bell, J. S.",
    title = "{On the Einstein-Podolsky-Rosen paradox}",
    reportNumber = "RX-1376",
    doi = "10.1103/PhysicsPhysiqueFizika.1.195",
    journal = "Physics Physique Fizika",
    volume = "1",
    pages = "195--200",
    year = "1964"
}

@article{Clauser:1969ny,
    author = "Clauser, John F. and Horne, Michael A. and Shimony, Abner and Holt, Richard A.",
    title = "{Proposed experiment to test local hidden variable theories}",
    doi = "10.1103/PhysRevLett.23.880",
    journal = "Phys. Rev. Lett.",
    volume = "23",
    pages = "880--884",
    year = "1969"
}

@article{LeggettInequality,
    author = "Leggett, A. J",
    title = "{Nonlocal Hidden-Variable Theories and Quantum Mechanics: An Incompatibility Theorem}",
    doi = "10.1023/A:1026096313729",
    journal = "Foundations of Physics",
    volume = "33",
    pages = "1469--1493",
    year = "2003"
}

@article{LeggettInequalityExp,
    author = "Gr{\"o}blacher, Simon and Paterek, Tomasz and Kaltenbaek, Rainer and Brukner, {\v{C}}aslav and {\.{Z}}ukowski, Marek and Aspelmeyer, Markus and Zeilinger, Anton",
    title = "{An experimental test of non-local realism}",
    eprint = "0704.2529",
    archivePrefix = "arXiv",
    primaryClass = "quant-ph",    
    doi = "10.1038/nature05677",
    journal = "Nature",
    volume = "446",
    pages = "871--875",
    year = "2007"
}

@article{PhysRevLett.99.210406,
  title = {Experimental Test of Nonlocal Realistic Theories Without the Rotational Symmetry Assumption},
  author = {Paterek, Tomasz and Fedrizzi, Alessandro and Gr\"oblacher, Simon and Jennewein, Thomas and \ifmmode \dot{Z}\else \.{Z}\fi{}ukowski, Marek and Aspelmeyer, Markus and Zeilinger, Anton},
  journal = {Phys. Rev. Lett.},
  volume = {99},
  issue = {21},
  pages = {210406},
  numpages = {4},
  year = {2007},
  month = {Nov},
  publisher = {American Physical Society},
  doi = {10.1103/PhysRevLett.99.210406},
  eprint = "0708.0813",
  archivePrefix = "arXiv",
  primaryClass = "quant-ph",  
  url = {https://link.aps.org/doi/10.1103/PhysRevLett.99.210406}
}

@article{PhysRevLett.99.210407,
  title = {Experimental Falsification of Leggett's Nonlocal Variable Model},
  author = {Branciard, Cyril and Ling, Alexander and Gisin, Nicolas and Kurtsiefer, Christian and Lamas-Linares, Antia and Scarani, Valerio},
  journal = {Phys. Rev. Lett.},
  volume = {99},
  issue = {21},
  pages = {210407},
  numpages = {4},
  year = {2007},
  month = {Nov},
  publisher = {American Physical Society},
  doi = {10.1103/PhysRevLett.99.210407},
  eprint = "0708.0584",
  archivePrefix = "arXiv",
  primaryClass = "quant-ph",    
  url = {https://link.aps.org/doi/10.1103/PhysRevLett.99.210407}
}

@article{PhysRevA.77.032339,
  title = {Experimental test of nonlocal realism using a fiber-based source of polarization-entangled photon pairs},
  author = {Eisaman, M. D. and Goldschmidt, E. A. and Chen, J. and Fan, J. and Migdall, A.},
  journal = {Phys. Rev. A},
  volume = {77},
  issue = {3},
  pages = {032339},
  numpages = {4},
  year = {2008},
  month = {Mar},
  publisher = {American Physical Society},
  doi = {10.1103/PhysRevA.77.032339},
  url = {https://link.aps.org/doi/10.1103/PhysRevA.77.032339}
}

@article{nphys1020,
  title = {Testing quantum correlations versus single-particle properties within Leggett's model and beyond},
  author = {Branciard, Cyril and Brunner, Nicolas and Gisin, Nicolas and Kurtsiefer, Christian and Lamas-Linares, Antia and Ling, Alexander and Scarani, Valerio},
  eprint = "0801.2241",
  archivePrefix = "arXiv",
  primaryClass = "quant-ph",   
  journal = {Nature Physics},
  volume = {4},
  pages = {681--685},
  year = {2008},
  doi = {10.1038/nphys1020}
}

@article{Romero_2010,
doi = {10.1088/1367-2630/12/12/123007},
url = {https://dx.doi.org/10.1088/1367-2630/12/12/123007},
year = {2010},
month = {dec},
volume = {12},
number = {12},
pages = {123007},
author = {Romero, J and Leach, J and Jack, B and Barnett, S M and Padgett, M J and Franke-Arnold, S},
title = {Violation of Leggett inequalities in orbital angular momentum subspaces},
journal = {New Journal of Physics}
}

@article{Hasegawa_2012,
doi = {10.1088/1367-2630/14/2/023039},
url = {https://dx.doi.org/10.1088/1367-2630/14/2/023039},
year = {2012},
month = {feb},
publisher = {IOP Publishing},
volume = {14},
number = {2},
pages = {023039},
author = {Hasegawa, Yuji and Schmitzer, Claus and Bartosik, Hannes and Klepp, J{\"u}rgen and Sponar, Stephan and Durstberger-Rennhofer, Katharina and Badurek, Gerald},
title = {Falsification of Leggett's model using neutron matter waves},
journal = {New Journal of Physics}
}

@article{Wootters:1997id,
    author = "Wootters, William K.",
    title = "{Entanglement of formation of an arbitrary state of two qubits}",
    eprint = "quant-ph/9709029",
    archivePrefix = "arXiv",
    doi = "10.1103/PhysRevLett.80.2245",
    journal = "Phys. Rev. Lett.",
    volume = "80",
    pages = "2245--2248",
    year = "1998"
}

@article{Gisin:1991vpb,
    author = "Gisin, N.",
    title = "{Bell's inequality holds for all non-product states}",
    doi = "10.1016/0375-9601(91)90805-I",
    journal = "Phys. Lett. A",
    volume = "154",
    number = "5-6",
    pages = "201--202",
    year = "1991"
}

@article{2020SciPy-NMeth,
  author  = {Virtanen, Pauli and Gommers, Ralf and Oliphant, Travis E. and Haberland, Matt and Reddy, Tyler and Cournapeau, David and Burovski, Evgeni and Peterson, Pearu and Weckesser, Warren and Bright, Jonathan and {van der Walt}, St{\'e}fan J. and Brett, Matthew and Wilson, Joshua and Millman, K. Jarrod and Mayorov, Nikolay and Nelson, Andrew R. J. and Jones, Eric and Kern, Robert and Larson, Eric and Carey, C J and Polat, {\.I}lhan and Feng, Yu and Moore, Eric W. and {VanderPlas}, Jake and Laxalde, Denis and Perktold, Josef and Cimrman, Robert and Henriksen, Ian and Quintero, E. A. and Harris, Charles R. and Archibald, Anne M. and Ribeiro, Ant{\^o}nio H. and Pedregosa, Fabian and {van Mulbregt}, Paul and {SciPy 1.0 Contributors}},
  title   = {{{SciPy} 1.0: Fundamental Algorithms for Scientific Computing in Python}},
  journal = {Nature Methods},
  year    = {2020},
  volume  = {17},
  pages   = {261--272},
  adsurl  = {https://rdcu.be/b08Wh},
  doi     = {10.1038/s41592-019-0686-2},
}

@article{Khan:2020seu,
    author = "Khan, Abdul Sattar and Li, Jun-Li and Qiao, Cong-Feng",
    title = "{Test of nonlocal hidden variable theory by the Leggett inequality in high energy physics}",
    eprint = "2003.04669",
    archivePrefix = "arXiv",
    primaryClass = "quant-ph",
    doi = "10.1103/PhysRevD.101.096016",
    journal = "Phys. Rev. D",
    volume = "101",
    number = "9",
    pages = "096016",
    year = "2020"
}

@article{Shi:2019kjf,
    author = "Shi, Yu and Yang, Ji-Chong",
    title = "{Entangled baryons: violation of Inequalities based on local realism assuming dependence of decays on hidden variables}",
    eprint = "1912.04111",
    archivePrefix = "arXiv",
    primaryClass = "hep-ph",
    doi = "10.1140/epjc/s10052-020-7684-5",
    journal = "Eur. Phys. J. C",
    volume = "80",
    number = "2",
    pages = "116",
    year = "2020"
}

@article{BESIII:2012ion,
    author = "Ablikim, M. and others",
    collaboration = "BESIII",
    title = "{Study of $J/\psi\to p\bar{p}$ and $J/\psi\to n\bar{n}$}",
    eprint = "1205.1036",
    archivePrefix = "arXiv",
    primaryClass = "hep-ex",
    doi = "10.1103/PhysRevD.86.032014",
    journal = "Phys. Rev. D",
    volume = "86",
    pages = "032014",
    year = "2012"
}

@article{BESIII:2017kqw,
    author = "Ablikim, Medina and others",
    collaboration = "BESIII",
    title = "{Study of $J/\psi$ and $\psi(3686)$ decay to $\Lambda\bar{\Lambda}$ and $\Sigma^0\bar{\Sigma}^0$ final states}",
    eprint = "1701.07191",
    archivePrefix = "arXiv",
    primaryClass = "hep-ex",
    doi = "10.1103/PhysRevD.95.052003",
    journal = "Phys. Rev. D",
    volume = "95",
    number = "5",
    pages = "052003",
    year = "2017"
}

@article{Shi:2019mlf,
    author = "Shi, Yu and Yang, Ji-Chong",
    title = "{Particle physics violating crypto-nonlocal realism: Entangled mesons}",
    eprint = "1909.10626",
    archivePrefix = "arXiv",
    primaryClass = "hep-ph",
    doi = "10.1140/epjc/s10052-020-08430-9",
    journal = "Eur. Phys. J. C",
    volume = "80",
    number = "9",
    pages = "861",
    year = "2020"
}

@article{Zhang:2024,
    author = "Zhang, Dongkai and Qiu, Xiaodong and Chen, Lixiang",
    title = "{Geometric interpretation and experimental test of Leggett inequalities with nonmaximally entangled states}",
    doi = "10.1364/OE.514423",
    journal = "Opt. Express",
    volume = "32",
    number = "6",
    pages = "10648--10659",
    year = "2024"
}

\end{document}